\documentclass[5p,times,twocolumn]{elsarticle}
\usepackage{amsmath,amssymb,amsthm}
\usepackage{graphicx}
\usepackage{booktabs}
\usepackage{xcolor}
\usepackage{url}
\usepackage[hidelinks]{hyperref}
\newtheorem{proposition}{Proposition}
\begin{document}

\begin{frontmatter}

\title{Person-Based Conformal Calibration of Heart Rate Prediction Intervals from Wrist Photoplethysmography Across Wearers and Activities}

\author{Lina Jarboui\corref{cor1}}
\ead{lina.jarboui@univ-grenoble-alpes.fr}
\cortext[cor1]{Corresponding author}
\affiliation{organization={Univ. Grenoble Alpes, CNRS, UMR 5525, VetAgro Sup, Grenoble INP, TIMC},
            postcode={38000},
            city={Grenoble},
            country={France}}

\begin{abstract}
Wrist-worn devices routinely estimate heart rate (HR) from photoplethysmography (PPG) in daily life, yet wrist motion and inter-individual variability can drive an estimate far from the true value without any warning. Prediction intervals can convey this uncertainty, but intervals calibrated over pooled windows may leave some wearers and activities below their nominal coverage. In this paper, wrist PPG HR intervals are calibrated with the person as the exchangeable unit, using an error scale based on three signal descriptors that applies to any HR estimator. Under split calibration and exchangeability of persons, hierarchical person-level calibration guarantees at least 90\% marginal coverage for a window of a new wearer, and a person-quantile variant guarantees, with probability at least 90\%, that at least 90\% of a new wearer's windows are covered. On PPG-DaLiA and WESAD calibrated separately, window-level and person-level calibration brought 18 and 29 of 30 participants to target. On the external GalaxyPPG dataset, window-level, person-level and person-quantile calibration brought 14, 21 and 23 of 23 participants to target, with median widths of 15, 18 and 20~bpm, and the learned estimator BeliefPPG showed the same pattern. Coverage nevertheless dropped to 52\% and 46\% during jogging and running. In an exploratory cross-sensor experiment, adding 30 participants of the sports dataset PPG-Sport to the calibration persons shifted interval width toward motion and, at equal median width, raised running coverage by 14 points. The person-quantile, motion-stratified and cross-sensor variants were added after inspecting the GalaxyPPG results, and the cross-fitted results are empirical.
\end{abstract}


\end{frontmatter}

\section{Introduction}

Wrist photoplethysmography (PPG) has become the standard means of monitoring heart rate (HR) continuously during daily life. Wrist motion, changes in sensor contact and variations in peripheral perfusion can mask the cardiac component of the signal, in which case the estimator may report a value far from the true HR without any indication of failure. Spectral tracking and learned estimators have substantially reduced these errors \cite{zhang2015troika,reiss2019deep,ismail2021review}, yet errors remain large during intense motion. A point estimate alone does not inform the user, or a downstream algorithm, of when it can be trusted. This matters beyond fitness tracking, as wrist HR is increasingly used for ambulatory monitoring, where an undetected error can trigger a false alarm or be read as tachycardia or bradycardia. Calibrated intervals would let a device withhold or flag unreliable readings and help clinicians separate physiological events from artifacts.

Several approaches attach a measure of reliability to the estimate. Signal quality indices flag unreliable windows \cite{elgendi2016optimal,orphanidou2015signal}, but they do not provide an interval with a stated coverage. BeliefPPG provides a predictive distribution over HR values \cite{bieri2023beliefppg}, and other uncertainty techniques have been compared for PPG-based blood pressure and atrial fibrillation \cite{bench2025variational,bench2026systematic}. For blood pressure estimation, Bench et al. reported lower coverage when calibration and evaluation used different participants \cite{bench2026systematic}. Conformal prediction offers finite-sample coverage guarantees under exchangeability of the calibration and test data \cite{vovk2005algorithmic,lei2018distribution,angelopoulos2023gentle}, with widths that adapt to the input through normalized scores or conformalized quantile regression (CQR) \cite{lei2018distribution,romano2019cqr}. It has been applied to wearable cuffless blood pressure \cite{shen2025conformal}, and Mondrian and group-conditional variants target coverage within predefined classes \cite{vovk2005algorithmic,romano2020malice,gibbs2025conditional}.

For wrist PPG, these guarantees rest on an assumption that rarely holds. Overlapping windows from the same wearer share physiology and recording conditions and are therefore not exchangeable, and pooling them grants longer recordings a larger influence on both calibration and evaluation. Moreover, an average coverage of 90\% over windows reveals neither how many wearers individually reach 90\% nor whether the intervals remain valid during the activities in which the estimator fails. Hierarchical conformal methods address this issue by treating groups, here participants, as the exchangeable units. Dunn et al. compared pooling of the group distributions with single and repeated subsampling of one observation per group \cite{dunn2023twolayer}, and Lee et al. gave finite-sample guarantees for hierarchical data \cite{lee2026hierarchical}. To the best of the author's knowledge, these methods have not yet been evaluated for wrist PPG HR estimation, either by wearer or by activity.

This paper investigates how to provide calibrated HR intervals to a new wearer of a wrist PPG device, and how their coverage depends on the activity performed. The proposed calibration is independent of how the HR is estimated. It requires only the estimate and a scale of its error, given here by three descriptors computed from the PPG and the accelerometer or by the uncertainty that the estimator itself provides, and therefore applies equally to a spectral tracker and to a neural network, provided that the estimator and the descriptors are suited to the sensor. The contributions are threefold. First, it formulates the calibration of wrist PPG HR intervals with the person as the exchangeable unit, using an error scale based on three signal descriptors. Two objectives are formulated at the level of the person, the coverage of a window of a new wearer and the probability that a new wearer reaches the target, with their finite-sample guarantees for hierarchical person-level calibration \cite{lee2026hierarchical} and for a person-quantile variant. Second, it evaluates these calibrations by wearer on two development datasets and on an external one, with a spectral tracker and with the learned estimator BeliefPPG \cite{bieri2023beliefppg}, and identifies the source of their gain and its cost in interval width. Third, it analyzes coverage by activity, shows that a scale learned from predominantly calm data leaves intense motion under-covered, and compares two remedies in exploratory experiments, calibration within motion classes and the addition of motion-rich calibration persons recorded with another wristband, the Empatica EmbracePlus. These remedies, like the person-quantile variant, were designed after inspecting the external results, so their evaluation is exploratory and their confirmation on independent data is left for future work.

The remainder of this paper is organized as follows. Section~\ref{sec:methods} describes the data and the methods, Section~\ref{sec:theory} states the guarantees and their scope, Section~\ref{sec:results} reports the results, including a complementary experiment with BeliefPPG and an exploratory cross-sensor calibration, Section~\ref{sec:discussion} discusses them and Section~\ref{sec:conclusion} concludes. Proofs are given in Appendix~A, the direct application to PPG-Sport in Appendix~B, and further analyses in the Supplementary Material.

\section{Materials and Methods}\label{sec:methods}

\begin{figure*}[t]
\centering
\includegraphics[width=0.78\textwidth]{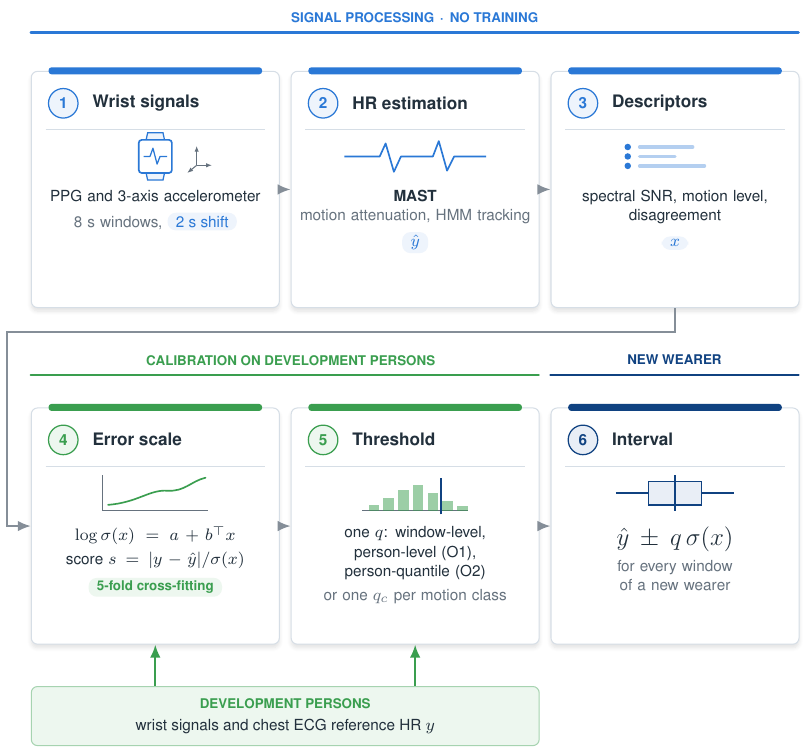}
\caption{Procedure. The scale model and the threshold $q$ are learned from development persons with an ECG reference, then applied unchanged to a new wearer. Window-level, person-level and person-quantile calibration compute a single threshold $q$, so they rescale the same intervals. Motion-stratified calibration computes one threshold $q_c$ per motion class, which changes their shape.}
\label{fig:procedure}
\end{figure*}

\subsection{Datasets}

PPG-DaLiA, WESAD and GalaxyPPG use the Empatica E4 wristband, which records PPG at 64~Hz and a three-axis accelerometer at 32~Hz. HR is defined on 8~s windows with a 2~s shift, following PPG-DaLiA \cite{reiss2019deep}. PPG-DaLiA and WESAD form the development data, on which the scale model and the thresholds are fitted. GalaxyPPG serves as the external dataset and is used for evaluation only. PPG-Sport, recorded with the Empatica EmbracePlus, is used only in the exploratory cross-sensor calibration of Section~\ref{sec:crosssensor}.

\textit{PPG-DaLiA} \cite{reiss2019deep} contains 15 participants recorded for about 2.5~h each during daily activities (sitting, stairs, table soccer, cycling, driving, lunch, walking and office work). The reference HR distributed with the dataset was used.

\textit{WESAD} \cite{schmidt2018wesad} contains 15 participants recorded at rest, during a stress protocol (public speaking and mental arithmetic), during amusement and during meditation. The dataset provides the chest ECG at 700~Hz but no window-level HR. R peaks were detected with a Pan-Tompkins variant, and the instantaneous HR, $60/\mathrm{RR}$, was averaged over each window. An RR interval was considered valid if it lay between 0.3 and 2~s and within 30\% of the median of its 11 neighbors, and a window was kept if at least 70\% of its RR intervals, and at least four, were valid. This quality control excluded 0.62\% of the windows. Applied to PPG-DaLiA, the same procedure retained 98.2\% of the windows and agreed with the reference HR of the dataset authors to within a mean absolute difference of 0.46~bpm.

\textit{GalaxyPPG} \cite{park2025galaxyppg} contains 24 participants recorded with a Galaxy Watch 5, an Empatica E4 and a Polar H10 chest strap, during rest, stress tasks, typing, walking, jogging and running. The E4 PPG and accelerometer served as estimator inputs, and the Polar H10 ECG, processed as for WESAD, as the HR reference. The Galaxy Watch 5 signals were not used, so this evaluation assesses transfer across datasets rather than across wrist sensors. The chest clock was aligned on the wrist clock by cross-correlating the motion envelopes of the two accelerometers, a procedure that uses neither the PPG nor the HR. The estimated offset was nonzero for 7 participants, reached at most 3.2~s and was corrected before windowing. Participant P01 has no event log and was excluded. No parameter of MAST or of the scale model was fitted on GalaxyPPG.

\textit{PPG-Sport} \cite{hu2026ppgsport} contains 30 participants recorded with an Empatica EmbracePlus on each wrist for 8~min in each of six conditions: stationary, walking, running, badminton, table tennis and basketball. The dataset provides one PPG channel and a three-axis accelerometer at 64~Hz for each wrist, synchronized with the ECG of a Polar H10 chest strap, and a reference HR from the R peaks of this ECG on the same 8~s windows shifted by 2~s, which was used. The single PPG channel distributed with the dataset was used as provided. The accelerometer was downsampled to 32~Hz with a polyphase anti-aliasing filter, and each recording was processed separately. The left wrist was selected before any result was computed, and the right wrist served as a sensitivity analysis.

The development data contain 30 participants and 107\,811 windows, with a reference HR between 42 and 187~bpm. In GalaxyPPG, 4 of the 43\,128 windows had a reference between 32 and 36~bpm during jogging, which may reflect missed R peaks. These windows were nevertheless retained.

\subsection{Heart rate estimator}\label{sec:estimator}

The HR is estimated by MAST, a motion-attenuated spectral tracker that suppresses motion components in the PPG spectrum and tracks the HR over time with a hidden Markov model. Being a signal-processing method without any learned parameters, it can be applied to a new population without retraining, provided that the same sensor type is used. The PPG and the three accelerometer axes are band-pass filtered between 0.5 and 4~Hz with a fourth-order Butterworth filter applied forward and backward over the recording. For each window, the power spectra are computed with a Hann window and zero padding to 8192 points, then max-pooled on a grid of 1~bpm from 40 to 200~bpm. Let $P_t(f)$ be the PPG spectrum and $A_t(f)$ the sum of the accelerometer spectra, computed at the native 32~Hz, normalized to a maximum of one and widened by $\pm 2$~bpm. The motion-attenuated spectrum is
\begin{equation}
S_t(f) = P_t(f)\,\bigl(1 - \lambda_t A_t(f)\bigr)^2,
\end{equation}
where $\lambda_t = \min(1, v_t / 0.05)$ and $v_t$ is the standard deviation of the accelerometer magnitude in g, so that the attenuation is negligible at rest and complete during strong motion.

The hidden Markov model \cite{rabiner1989tutorial} has the HR on the grid as its state. Between two windows, it follows a Gaussian random walk with a standard deviation of 3~bpm and steps of at most 20~bpm, and it may jump to any state with a log-penalty of 12, which allows the tracker to recover after a loss of lock. The log-likelihood of state $f$ is $0.5 \log \bigl(S_t(f)/\sum_g S_t(g) + 10^{-6}\bigr)$. The estimate $\hat y_t$ is the state that maximizes the forward Viterbi recursion at window $t$, without backtracking, so the tracker uses only past and present spectra. The spectra, however, are derived from zero-phase Butterworth filtering of the whole recording, which renders the implemented estimator non-causal. The four settings (0.05~g, 3~bpm, 12 and 0.5) were chosen among a few variants by their mean absolute error on all 30 development participants, without nesting and without using coverage. To bound the resulting optimism, each setting was varied on a grid of half, equal and double values ($3^4$ combinations), and the setting with the lowest mean absolute error on 29 participants, the same criterion as above and still without using coverage, was applied to the held-out one. This nested selection gave a mean absolute error of 9.2~bpm on PPG-DaLiA and 7.2~bpm on WESAD, against 9.9 and 7.3~bpm with the settings used, so these settings are slightly suboptimal rather than optimistically tuned.

\subsection{Signal descriptors}

Three descriptors characterize, for each window, the conditions under which the estimate is likely to be wrong.
\begin{itemize}
\item The \textit{spectral SNR} is the ratio, in dB, between the power of the PPG spectrum within 0.1~Hz of $\hat y_t$ and of its harmonic, and the rest of the 0.5--4~Hz band. A clean pulse wave concentrates its power at the HR and its harmonic, whereas noise and artifacts spread it across the band.
\item The \textit{motion level} is $\log_{10}(v_t + 10^{-3})$. Wrist acceleration displaces the tissue under the sensor and introduces spectral components at the movement cadence, which the tracker may follow instead of the HR.
\item The \textit{disagreement} is $|\hat y_t - y^{\mathrm{beat}}_t|$, clipped at 60~bpm, where $y^{\mathrm{beat}}_t$ is the HR given by the median interval between PPG peaks detected in the time domain (minimum distance 0.3~s, prominence at least 0.3 times the standard deviation of the filtered window). Since the spectral and time-domain estimates fail in different ways, they tend to disagree when the cardiac component is lost. With fewer than three peaks, the disagreement is set to 60~bpm, which occurred in 3.4\% of the development windows.
\end{itemize}

\subsection{Normalized score and scale model}

Let $e = y - \hat y$ be the error and $x$ the vector of descriptors. The error scale is modeled as
\begin{equation}
\log \sigma(x) = a + b^\top x,
\end{equation}
with $a$ and $b$ fitted by ordinary least squares on $\log(|e| + 1)$, every window having the same weight. The descriptors enter the model in their original units, without standardization. The normalized score is $s = |e|/\sigma(x)$, and the interval is $\hat y \pm q\,\sigma(x)$ for a calibrated threshold $q$, intersected with the HR grid of MAST, 40--200~bpm. This intersection affects coverage only for the four GalaxyPPG windows with a reference below 40~bpm, which count as not covered. The constant score $|e|$ and the CQR score \cite{romano2019cqr} were also compared (Supplementary Section~S1).

\subsection{Calibration at the level of the person}\label{sec:calibration}

Let persons $i = 1, \dots, m$ form the calibration set, with $n_i$ windows and scores $s_{i1}, \dots, s_{in_i}$, and let person $m+1$ be a new wearer. The calibrations described below differ only in the way the threshold is derived from these scores.

\textit{Window-level calibration} is standard split conformal calibration. It assigns the same weight to each of the $n = \sum_i n_i$ windows and uses the level $(1-\alpha)(1+1/n)$, a negligible correction here since $n$ is in the tens of thousands.

\textit{Person-level calibration} is the hierarchical calibration of Lee et al. \cite{lee2026hierarchical}. Let $F_i$ be the empirical distribution of the scores of person $i$ and $\hat F = \frac{1}{m}\sum_{i=1}^m F_i$ their average, in which each person has a total weight of $1/m$ whatever $n_i$. The threshold is
\begin{equation}
\hat q = \inf \bigl\{ q : \hat F(q) \geq (1-\alpha)(1 + 1/m) \bigr\},
\end{equation}
with $\hat q = +\infty$ when $(1-\alpha)(1+1/m) > 1$. The finite-sample correction is thus counted in persons rather than in windows. With a fixed score, the repeated subsampling method of Dunn et al. \cite{dunn2023twolayer} approximates this calibration when the number of subsamples is large, and their CDF pooling method uses the same mixture without the correction, which amounts to person-level calibration at a slightly larger $\alpha$ \cite{lee2026hierarchical}.

\textit{Person-quantile calibration} directly targets the number of wearers who reach the target. For person $i$, let $r_i$ be the $\lceil (1-\alpha) n_i \rceil$-th smallest of its scores, so that the coverage of person $i$ reaches $1-\alpha$ if and only if $q \geq r_i$. With $r_{(1)} \leq \dots \leq r_{(m)}$ these values sorted over the calibration persons, the threshold is
\begin{equation}
\tilde q = r_{(k)}, \qquad k = \lceil (1-\delta)(m+1) \rceil,
\end{equation}
with $\tilde q = +\infty$ when $k > m$. This amounts to split conformal prediction applied to one statistic per person.

\textit{Motion-stratified calibration} is a Mondrian calibration \cite{vovk2005algorithmic}. It applies person-level calibration separately within three classes of the motion descriptor, whose edges are its terciles over the development windows, corresponding to $v_t$ of 0.012 and 0.10~g. Each class is assigned its own threshold, with equal weight per person and the correction counted in the persons who have windows in the class.

Window-level and person-level calibration were planned from the outset. Person-quantile and motion-stratified calibration were introduced after inspection of the first GalaxyPPG results, prompted by the participants below target and by the low coverage during motion. Although their settings were defined on the development data only, their evaluation on GalaxyPPG is exploratory. The cross-sensor calibration of Section~\ref{sec:crosssensor} was added at the end of the study for the same reason and is likewise exploratory.

\subsection{Evaluation protocol and metrics}

The guarantees of Section~\ref{sec:theory} apply to split calibration, where the scale model is fitted on persons disjoint from the calibration and test persons. In the main experiments, scale-model fitting and threshold calibration are not performed on disjoint sets of persons, and their coverage is therefore assessed empirically. The scores are obtained by cross-fitting over five folds of persons, stratified by dataset, each fold being scored by a scale model fitted on the other four. Unlike CV+ and jackknife+ \cite{barber2021jackknife}, which keep the fold models to build the intervals, a single scale model is then refitted on all calibration persons. On the development data, each participant was held out in turn, and the folds, the scores, the scale model and the threshold were recomputed on the remaining participants, either within PPG-DaLiA, within WESAD, or on both together. The only exception is the settings of MAST, which were chosen beforehand on all development participants. For GalaxyPPG, the scale model and the thresholds were obtained once from the 30 development participants and applied without change, with the level $(1-\alpha)(1+1/30) = 93.0\%$ for person-level calibration and $k = 28$ for person-quantile calibration. Throughout, $\alpha = \delta = 0.1$.

The coverage of a person is defined as the fraction of its windows whose interval contains the reference HR. The criteria, fixed before the first development experiments, are applied in order: the number of persons whose coverage reaches 90\%, the coverage of the worst person, and the median interval width. The mean coverage, defined as the unweighted mean of the per-person coverages, is also reported, and it differed from the coverage over all windows by at most 0.4 points. Coverage per activity is pooled over the windows of each condition.

Four complementary analyses help interpret these results. A coverage-width curve applies one global threshold, from 0.5 to 12, to the normalized scores of all participants. A participant bootstrap \cite{field2007bootstrapping} of 2000 resamples, with fixed thresholds, gives intervals for the number of persons at target, without the variability of the calibration itself. An ablation crosses the two weightings (per window or per person) with the level $(1-\alpha)(1+1/N)$, with $N = n$ or $N = m$, and is compared with the methods of Dunn et al. (Supplementary Section~S5). Finally, rejecting the windows with the largest $\sigma(x)$ quantifies how well the scale ranks windows by error. A split version with disjoint fitting, calibration and test persons and the sensitivity to the folds are reported in Supplementary Sections~S6 and~S1, and a complementary experiment with the learned estimator BeliefPPG \cite{bieri2023beliefppg} in Section~\ref{sec:belief}. In the cross-sensor experiment, the 30 PPG-Sport participants were added to the 30 development participants, the folds, scores, scale model and thresholds were recomputed on these 60 persons, and the result was applied to GalaxyPPG. MAST and the motion-class edges were not changed. The 60 persons contributed 107\,811 development and 42\,660 PPG-Sport windows, so PPG-Sport carried 28\% of the windows in the least-squares fit of the scale model, where every window has the same weight, but half of the persons in the person-level thresholds. With $m = 60$, person-level calibration used the level $(1-\alpha)(1+1/60) = 91.5\%$ and person-quantile calibration used $k = \lceil 0.9 \times 61 \rceil = 55$. The gains in coverage per activity come from a participant bootstrap of the 23 GalaxyPPG participants (2000 resamples), with the scale models and thresholds held fixed, applied to the paired difference in coverage pooled over the windows of each activity.

\section{Statistical Guarantees and Their Scope}\label{sec:theory}

For a threshold $q$, let $C_{m+1}(q)$ be the coverage of the new person. The two objectives are
\begin{align}
&\text{(O1)}\quad \mathbb{E}\bigl[C_{m+1}(q)\bigr] \geq 1-\alpha, \\
&\text{(O2)}\quad \Pr\bigl(C_{m+1}(q) \geq 1-\alpha\bigr) \geq 1-\delta.
\end{align}
O1 requires that a uniformly sampled window of a new wearer be covered with probability at least $1-\alpha$. It holds on average over persons and may therefore leave some of them below target. O2 requires that the coverage over the wearer's recording reach $1-\alpha$, with probability at least $1-\delta$ over persons and calibration data, which corresponds to the number of persons at target used as the main criterion.

Both propositions assume that the scale model is fitted on persons other than the calibration persons and the new person, and held fixed, and that, conditionally on these fitting data, the $m+1$ persons are exchangeable as persons. They hold regardless of the dependence between the windows of a person. Proofs are given in Appendix~A.

\begin{proposition}\label{prop:coverage}
Person-level calibration satisfies O1, that is, $\mathbb{E}[C_{m+1}(\hat q)] \geq 1-\alpha$.
\end{proposition}

\begin{proposition}\label{prop:quantile}
Person-quantile calibration satisfies O2, that is, $\Pr\bigl(C_{m+1}(\tilde q) \geq 1-\alpha\bigr) \geq 1-\delta$.
\end{proposition}

The factor $1+1/m$ of Proposition~\ref{prop:coverage} reflects the person being the exchangeable unit, and it depends on the number of persons rather than on the number of windows. At $\alpha = \delta = 0.1$, both calibrations need at least nine calibration persons for a finite threshold, and with 14 calibration persons, $\tilde q$ is the largest $r_i$. Applied within each motion class, Proposition~\ref{prop:coverage} gives a marginal guarantee conditional on the class, under conditions given in Appendix~A.

The scope of these guarantees is limited. Neither objective ensures coverage for every person or for each activity of a person. The guarantees hold before the intersection with 40--200~bpm, and after it only when the reference lies in that range. Since the cross-fitted implementation does not separate fitting and calibration persons, its coverage is assessed empirically. On GalaxyPPG, exchangeability between development and external persons is not established, and the external results are therefore empirical as well. Finally, the settings of MAST were chosen on all development participants, but a nested selection (Section~\ref{sec:estimator}) revealed no optimistic bias in its error, the settings used being 0.1 to 0.7~bpm worse, and the GalaxyPPG results are not affected.

\section{Results}\label{sec:results}

\subsection{Accuracy of the estimator and of the scale}\label{sec:accuracy}

The mean absolute error (MAE) of MAST, averaged over participants (mean $\pm$ SD), was $9.9 \pm 4.0$~bpm on PPG-DaLiA, $7.3 \pm 2.4$~bpm on WESAD and $8.3 \pm 3.4$~bpm on GalaxyPPG. On PPG-DaLiA, Reiss et al. reported 20.5, 15.6 and 11.1~bpm for the classical methods of Sch\"ack et al., SpaMa and SpaMaPlus, and 7.65~bpm for their best convolutional network, under their own protocol \cite{reiss2019deep}. MAST thus lies between the classical and the learned methods, with the caveat that its settings were chosen on the development data. A head-to-head comparison under a common protocol was not sought, because the contribution concerns the calibration, which was also applied to the learned estimator BeliefPPG. The error ranged from 2 to 4~bpm at rest but reached 29~bpm on stairs, 23~bpm during table soccer, 18~bpm during cycling and walking, and 21~bpm during the WESAD stress condition. Fitted on all development data, the scale model explained 38\% of the in-sample variance of $\log(|e|+1)$. A one-standard-deviation increase in disagreement, spectral SNR or motion level changed the fitted $\log(|e|+1)$ by 0.48, $-0.20$ or 0.12, and the Spearman correlation between interval width and absolute error was 0.54 on PPG-DaLiA, 0.55 on WESAD and 0.60 on GalaxyPPG. With person-level calibration, the normalized and CQR scores performed comparably, and both halved the width of constant intervals (Supplementary Section~S1).

\subsection{Coverage by wearer on the development data}

\begin{figure*}[t]
\centering
\includegraphics[width=\textwidth]{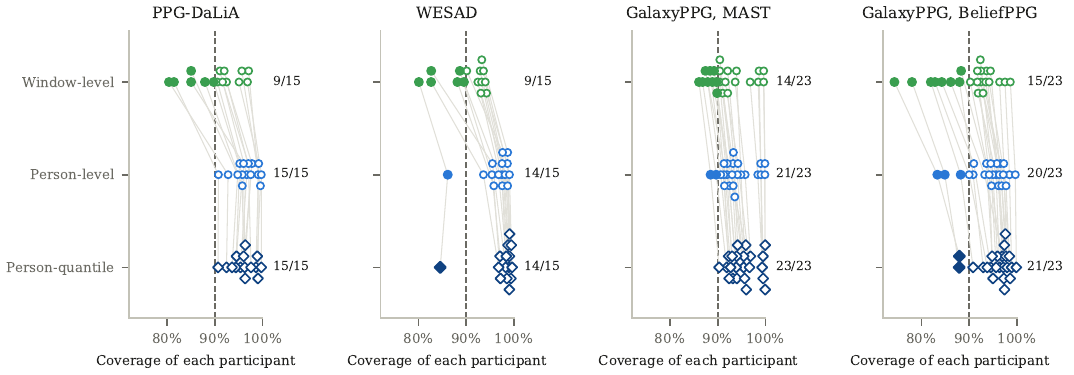}
\caption{Coverage of each participant with the three calibrations (normalized score). PPG-DaLiA and WESAD: calibration within each dataset. GalaxyPPG with MAST: calibration on PPG-DaLiA and WESAD. GalaxyPPG with BeliefPPG: complementary experiment, calibration on the other GalaxyPPG participants. Each marker is one participant, filled when its coverage is below the 90\% target (dashed line), and light lines join the same participant across calibrations. The counts give the participants at target.}
\label{fig:coverage}
\end{figure*}

Table~\ref{tab:main} and the two left panels of Fig.~\ref{fig:coverage} report the coverage of each participant. With window-level calibration, the mean coverage was close to 90\%, yet only 9 of 15 participants reached the target in each dataset, and the worst participant fell to 80\%. Person-level and person-quantile calibration both brought 15 of 15 participants to target in PPG-DaLiA and 14 of 15 in WESAD, that is, 29 of 30. With person-level calibration, the mean coverage rose to 96.5\% and 96.4\%, close to the level $(1-\alpha)(1+1/14) = 96.4\%$ required with 14 calibration persons, and the median width grew from 25 to 37~bpm in PPG-DaLiA and from 21 to 34~bpm in WESAD. In the participant bootstrap, which holds the thresholds fixed and therefore ignores the variability of the calibration itself, the difference between person-level and window-level calibration was 11 participants (95\% interval 6 to 16). In WESAD, S11 had the largest within-person score quantile in each of the 14 splits in which it was in calibration, so that its stress errors determined the person-quantile threshold, which was 6~bpm wider than the person-level one.

\begin{table}[t]
\centering
\caption{Coverage of each participant on the development data (normalized score, leave-one-subject-out). At target: number of participants with coverage of at least 90\%. Mean cov.: unweighted mean of per-participant coverages. Width: median and mean over all test windows.}
\label{tab:main}
\footnotesize
\setlength{\tabcolsep}{2.5pt}
\begin{tabular}{llccccc}
\toprule
Calibration & & At target & Worst & Mean cov. & \multicolumn{2}{c}{Width (bpm)} \\
 & & & & & median & mean \\
\midrule
PPG-DaLiA & window & 9/15 & 80.4\% & 90.1\% & 25 & 34 \\
 & person & 15/15 & 90.7\% & 96.5\% & 37 & 48 \\
 & quantile & 15/15 & 90.7\% & 96.0\% & 35 & 46 \\
WESAD & window & 9/15 & 80.1\% & 89.9\% & 21 & 27 \\
 & person & 14/15 & 86.1\% & 96.4\% & 34 & 42 \\
 & quantile & 14/15 & 84.5\% & 97.6\% & 40 & 49 \\
Both & window & 19/30 & 79.9\% & 90.0\% & 24 & 31 \\
 & person & 25/30 & 83.5\% & 93.2\% & 28 & 37 \\
 & quantile & 27/30 & 86.2\% & 95.0\% & 32 & 41 \\
\bottomrule
\end{tabular}
\\[2pt]
\parbox{\columnwidth}{\footnotesize window: window-level, person: person-level, quantile: person-quantile calibration.}
\end{table}

This gain diminished as the number of calibration persons increased. With both datasets in calibration (29 persons), the level of person-level calibration dropped to 93.1\%, and it brought 25 of 30 participants to target with a median width of 28~bpm, against 27 of 30 with 32~bpm for person-quantile calibration and 19 of 30 for window-level calibration. The bootstrap differences were 6 participants (2 to 11) between person-level and window-level calibration and 2 (0 to 5) between person-quantile and person-level calibration. Window-level calibration already met O1 empirically, with mean coverages of 90.1\%, 89.9\% and 90.0\%, and its shortfall concerns the number of persons at target, closer to O2. The ablation identified the source of this gain. With the correction counted in windows, equal person weights did not change the number of persons at target in any setting, and with the correction counted in persons, window weights reproduced the whole gain. The CDF pooling method of Dunn et al. matched window-level calibration and their repeated subsampling matched person-level calibration, whereas single subsampling proved unstable, with 6 to 23 of 23 GalaxyPPG participants at target over 50 draws. In split calibration, person-level and person-quantile calibration both brought 27.1 of 30 development participants to target on average over 20 partitions (Supplementary Section~S6).

\subsection{External evaluation on GalaxyPPG}

\begin{table}[t]
\centering
\caption{External test on GalaxyPPG (23 participants), calibration on PPG-DaLiA and WESAD. At target: number of participants with coverage of at least 90\%. Mean cov.: unweighted mean of per-participant coverages. Width: median and mean over all test windows.}
\label{tab:galaxy}
\footnotesize
\setlength{\tabcolsep}{2.5pt}
\begin{tabular}{llccccc}
\toprule
Score & Calibration & At target & Worst & Mean cov. & \multicolumn{2}{c}{Width (bpm)} \\
 & & & & & median & mean \\
\midrule
constant & window & 11/23 & 80.4\% & 90.5\% & 49 & 48 \\
 & person & 15/23 & 81.3\% & 91.6\% & 63 & 61 \\
 & quantile & 23/23 & 92.4\% & 95.5\% & 98 & 99 \\
normalized & window & 14/23 & 86.1\% & 91.9\% & 15 & 25 \\
 & person & 21/23 & 88.5\% & 94.0\% & 18 & 29 \\
 & quantile & 23/23 & 90.3\% & 95.3\% & 20 & 32 \\
CQR & window & 12/23 & 86.0\% & 90.9\% & 12 & 22 \\
 & person & 22/23 & 89.6\% & 94.3\% & 14 & 24 \\
 & quantile & 23/23 & 90.6\% & 94.9\% & 16 & 26 \\
\bottomrule
\end{tabular}
\end{table}

Table~\ref{tab:galaxy} and the third panel of Fig.~\ref{fig:coverage} report the evaluation on 43\,128 windows from 23 participants. With window-level calibration, only 14 of 23 participants (normalized score) and 12 of 23 (CQR) reached the target. With person-level calibration, 21 and 22 of 23 participants did, and those below target remained within 1.5 points of 90\%. Person-quantile calibration brought all 23 participants to target with the three scores, and with the normalized score its worst participant reached 90.3\% while the median width grew from 18 to 20~bpm. The bootstrap difference was 7 participants (3 to 12) between person-level and window-level calibration and 2 (0 to 5) between person-quantile and person-level calibration, so the advantage of the person-quantile variant is not statistically established. Since most of the GalaxyPPG protocol is sedentary, the widths were narrower than on the development data and window-level calibration already reached a mean coverage of 91.9\%, which makes this evaluation comparatively easy. Excluding the 7 participants whose clock was shifted, or the 4 windows with a reference below 40~bpm, did not alter these conclusions (Supplementary Section~S5). In split calibration, the two calibrations brought 22.4 and 22.95 of 23 participants to target, with median widths 0.9 to 3.5~bpm larger than with cross-fitting.

\subsection{Coverage by activity}

\begin{figure*}[t]
\centering
\includegraphics[width=\textwidth]{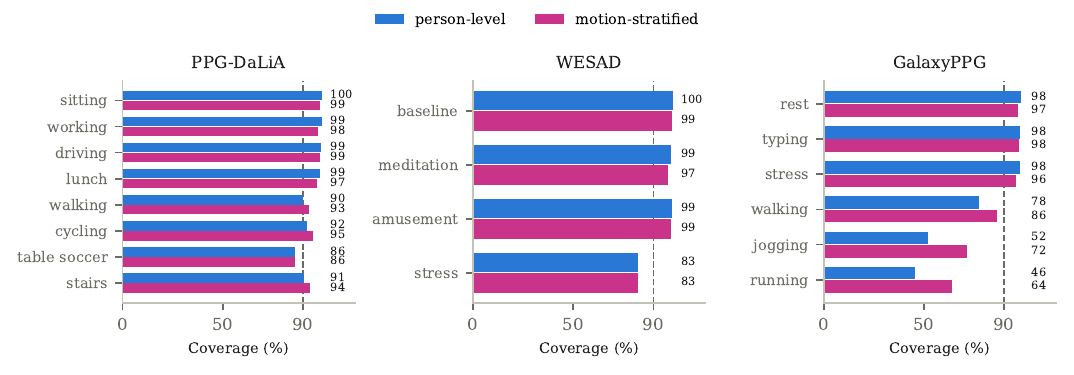}
\caption{Coverage per condition with person-level and motion-stratified calibration (normalized score). Coverage is the proportion of covered windows in each condition, pooled over participants. PPG-DaLiA and WESAD: calibration within each dataset. GalaxyPPG: calibration on PPG-DaLiA and WESAD, with protocol phases grouped into rest, typing, stress tasks, walking, jogging and running. The dashed line is the 90\% target.}
\label{fig:conditions}
\end{figure*}

A wearer at target over the whole recording may nonetheless be poorly covered during specific activities (Fig.~\ref{fig:conditions}). With person-level calibration, PPG-DaLiA reached 99\% to 100\% in the calm conditions and 86\% to 92\% during physical activities, while the median width grew from 19~bpm while sitting to 77~bpm on stairs. WESAD reached 99\% to 100\% at rest, during amusement and during meditation, but 83\% during stress. There, S11 was covered in 98\% to 100\% of its calm windows but in only 13\% of its stress windows, whose median error of 71~bpm exceeded the learned scale even though the descriptors flagged them (Supplementary Section~S4). In GalaxyPPG, coverage reached 98\% at rest, during typing and during the stress tasks, but dropped during walking (78\%), jogging (52\%) and running (46\%), where the error of MAST reached 27, 53 and 63~bpm. The intervals widened to median widths of 57, 86 and 79~bpm, which was insufficient for errors of this magnitude, and person-quantile calibration raised coverage during jogging and running only to 62\% and 53\%. Without jogging and running, person-level calibration covered 96.6\% of the windows and all 23 participants were at target. A single threshold cannot correct this imbalance, because it rescales all intervals by the same factor.

\begin{figure*}[t]
\centering
\includegraphics[width=\textwidth]{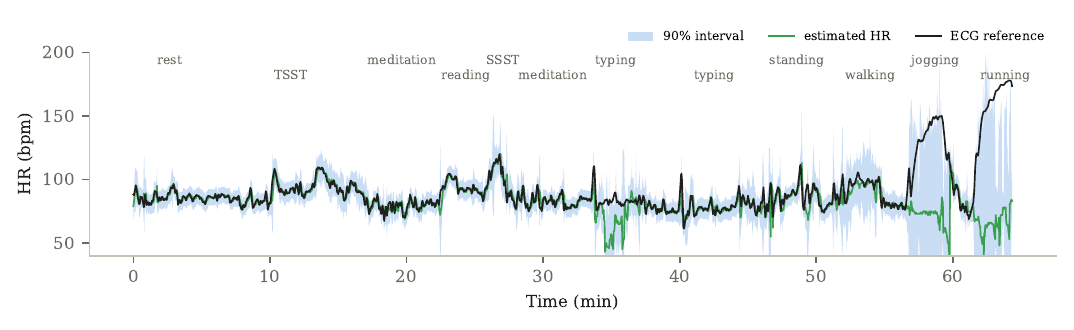}
\caption{Estimated HR, ECG reference and interval from person-level calibration at the nominal 90\% target for GalaxyPPG participant 12 (normalized score, calibration on PPG-DaLiA and WESAD). Labels mark the start of each protocol phase.}
\label{fig:example}
\end{figure*}

Fig.~\ref{fig:example} shows the recording of GalaxyPPG participant 12. This participant was chosen because it has the smallest summed standardized distance to the medians of coverage, median width and MAE over participants. The interval is narrow at rest, during the TSST and during meditation, and it widens when the estimator loses the cardiac peak during typing and walking. During jogging and running, the estimate stays near 75~bpm while the true HR rises to 175~bpm, and the wider interval still misses it.

Calibration within motion classes assigns a separate threshold to each class. On GalaxyPPG, it raised coverage from 78\% to 86\% during walking, from 52\% to 72\% during jogging and from 46\% to 64\% during running, with bootstrap gains of 9 (4 to 14), 20 (12 to 27) and 19 (12 to 26) points. These intervals reached median widths of 80, 112 and 103~bpm, close to 70\% of the 40--200~bpm range, and the calm phases lost 0 to 2 points. On the development data, it raised coverage during walking, cycling and stairs by 3 points in PPG-DaLiA and left stress at 83\% in WESAD. Calibrated on both datasets together, it gained 7 to 14 points during physical activities and lost 4 to 6 points during meditation and stress (Supplementary Section~S7). At the level of the wearer, it did not change the count, with 21 of 23 GalaxyPPG participants and 24 of 30 development participants at target, and bootstrap differences with person-level calibration of 0 ($-3$ to 3) and $-1$ ($-5$ to 3).

Section~\ref{sec:belief} shows the same pattern with the learned estimator BeliefPPG.

\subsection{Coverage-width trade-off and rejection}

\begin{table}[t]
\centering
\caption{Coverage-width trade-off (normalized score). At target: number of participants with coverage of at least 90\%. Width: median interval width of the calibration (bpm). Global: median width (bpm) that one threshold applied to all participants needs to bring at least as many participants to target, on a grid of thresholds with step 0.1. This threshold uses the reference HR of the evaluated participants, so it is an oracle used only to diagnose where the gain in participants comes from, not a deployable procedure. Development: leave-one-subject-out on PPG-DaLiA and WESAD together. GalaxyPPG: calibration on PPG-DaLiA and WESAD.}
\label{tab:tradeoff}
\footnotesize
\setlength{\tabcolsep}{2.6pt}
\begin{tabular}{lcccccc}
\toprule
 & \multicolumn{3}{c}{Development} & \multicolumn{3}{c}{GalaxyPPG} \\
\cmidrule(lr){2-4}\cmidrule(lr){5-7}
Calibration & At target & Width & Global & At target & Width & Global \\
\midrule
Window-level & 19/30 & 23.8 & 23.9 & 14/23 & 15.0 & 15.1 \\
Person-level & 25/30 & 28.3 & 28.3 & 21/23 & 17.7 & 17.3 \\
Person-quantile & 27/30 & 32.2 & 30.9 & 23/23 & 20.1 & 20.1 \\
Motion-stratified & 24/30 & 29.6 & 28.3 & 21/23 & 12.6 & 17.3 \\
\bottomrule
\end{tabular}
\end{table}

Table~\ref{tab:tradeoff} compares each calibration with one global threshold applied to all participants. For window-level and person-level calibration, a global threshold brought the same number of participants to target with a median width within 0.4~bpm, and person-quantile calibration needed 1.3~bpm more than a global threshold on the development data. Their gains in persons at target therefore stem from wider intervals rather than from a more favorable trade-off. Motion-stratified calibration brought 21 of 23 GalaxyPPG participants to target with a median width of 12.6~bpm, where a global threshold needed 17.3~bpm. This difference reflects the predominantly sedentary protocol. The calm motion class held 63\% of the windows, and its median width fell from 15.4 to 10.6~bpm, whereas the mean width was unchanged (28.1 against 28.7~bpm). On the development data, motion-stratified calibration needed 29.6~bpm where a global threshold needed 28.3~bpm.

The scale also ranks windows according to their reliability. Rejecting the 10\% of windows with the largest $\sigma(x)$ reduced the MAE from 8.3 to 4.3~bpm on GalaxyPPG and from 8.9 to 6.2~bpm on the pooled development data, and rejecting 20\% reduced it to 3.0 and 4.9~bpm.

\subsection{Complementary experiment with the learned estimator BeliefPPG}\label{sec:belief}
This experiment assesses whether the person-level calibrations also benefit a learned HR estimator. Unlike the GalaxyPPG test of MAST, the spectral tracker of the main text, it does not assess transfer across datasets. BeliefPPG \cite{bieri2023beliefppg} returns, for each position, an HR and the standard deviation of its posterior distribution. The released weights (version 0.3.1) were run on the PPG and the accelerometer with sum-product decoding, which uses a causal forward recursion. As detailed in Supplementary Section~S3, the alignment introduces a 2-s latency relative to the end of the matched reference window. BeliefPPG was developed on datasets that include PPG-DaLiA and WESAD, and its documentation does not state which data trained the released weights, so it was evaluated on GalaxyPPG only, which was published after the weights. The alignment of its outputs with the window grid was fixed on PPG-DaLiA and WESAD (Supplementary Section~S3). It left 43\,001 matched windows.

Each participant was calibrated on the 22 others in leave-one-subject-out, with the same nested cross-fitting. The scale model used the logarithm of the posterior standard deviation as its single descriptor. As a baseline, this standard deviation $\hat\sigma$ was read as that of a Gaussian distribution, giving $\hat y \pm 1.645\,\hat\sigma$ without calibration. BeliefPPG also provides a full distribution over HR classes from which intervals could be built directly \cite{bieri2023beliefppg}. Only its posterior SD was used, so this baseline is a simple and probably weak reading of its uncertainty.

BeliefPPG reached an MAE of $3.2 \pm 1.5$~bpm on its 43\,001 windows, against $8.2 \pm 3.4$~bpm for MAST on the same windows. The Gaussian approximation of the posterior gave a mean coverage of 90.5\%, but only 15 of 23 participants reached the target and the worst one fell to 76\% (Table~\ref{tab:belief}). With window-level, person-level and person-quantile calibration, 15, 20 and 21 of 23 participants reached the target, with median widths of 6, 8 and 9~bpm. Window weights with the person-count correction brought 19. Running coverage was 56\% with person-level and 59\% with person-quantile calibration, although running was included in the calibration recordings. Motion-stratified calibration, with the motion classes of the main text, raised coverage to 82\% during running and from 75\% to 90\% during jogging, with median widths of 63 and 50~bpm in these phases against 18 and 14~bpm. It brought 18 of 23 participants to target and increased the mean width from 10.9 to 16.8~bpm.

\begin{table}[t]
\centering
\caption{Complementary experiment: calibration of BeliefPPG within GalaxyPPG (23 participants, leave-one-subject-out). Gaussian: $\hat y \pm 1.645\,\hat\sigma$ from the posterior SD, without calibration. At target: number of participants with coverage of at least 90\%. Mean cov.: unweighted mean of per-participant coverages. Width: median and mean over all test windows.}
\label{tab:belief}
\footnotesize
\setlength{\tabcolsep}{2.5pt}
\begin{tabular}{lccccc}
\toprule
Intervals & At target & Worst & Mean cov. & \multicolumn{2}{c}{Width (bpm)} \\
 & & & & median & mean \\
\midrule
Gaussian (posterior SD) & 15/23 & 76.0\% & 90.5\% & 7 & 9 \\
Window-level & 15/23 & 74.3\% & 89.9\% & 6 & 9 \\
Person-level & 20/23 & 83.3\% & 94.0\% & 8 & 11 \\
Person-quantile & 21/23 & 87.9\% & 95.7\% & 9 & 13 \\
Motion-stratified & 18/23 & 81.9\% & 94.1\% & 7 & 17 \\
\bottomrule
\end{tabular}
\end{table}

With BeliefPPG, rejecting the 10\% of windows with the largest posterior SD reduced its MAE from 3.2 to 1.9~bpm.

\subsection{Exploratory cross-sensor calibration with motion-rich persons}\label{sec:crosssensor}

The failures during jogging and running suggest that the scale model had been exposed to too little intense motion. PPG-Sport provides such motion, albeit recorded with the EmbracePlus. Applied directly to its signals, with the scale model and the thresholds of the development data and no calibration on PPG-Sport, MAST did not transfer. Its MAE was $25.5 \pm 11.5$~bpm on the left wrist and $37.7 \pm 15.4$~bpm on the right, with 2.7~bpm in the stationary condition of the left wrist, because the tracker locked onto motion components during walking and the ball sports, and at most 2 of 30 PPG-Sport participants reached the target (Appendix~B). This failure concerns signal transfer rather than calibration. MAST and the descriptors were designed on E4 signals, and on the new wristband the error grew while the descriptors no longer ranked it, with a Spearman correlation of 0.08 between $\sigma(x)$ and $|e|$ during walking, so no threshold could cover it at a useful width. The calibration rules behaved as on the E4 data, with a coverage of 94\% to 97\% in the stationary condition and the same order between rules. These participants were therefore used not as a test set but as additional calibration persons, whose large errors under motion are precisely what the scale model lacked. In this experiment, the test signals come from the E4 of GalaxyPPG, so no signal transfer is involved at test time, and only the calibration persons change wristband. Since persons recorded with two wristbands are not exchangeable with those of GalaxyPPG, this experiment carries no guarantee and its results are purely empirical.

\begin{figure*}[t]
\centering
\includegraphics[width=\textwidth]{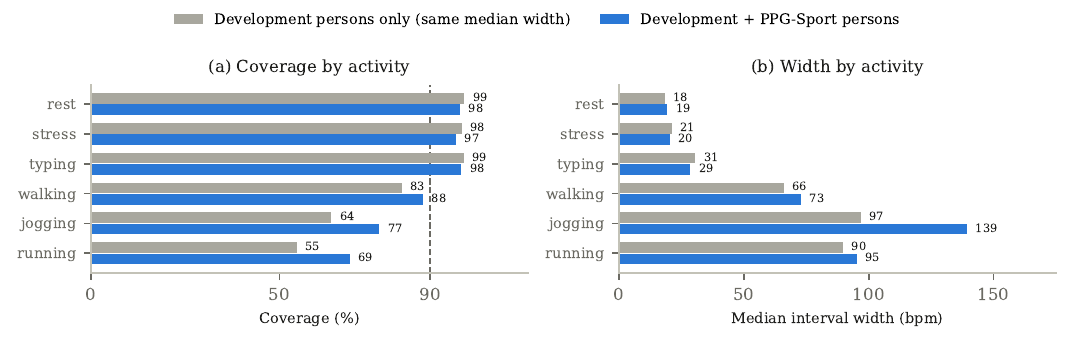}
\caption{Exploratory cross-sensor calibration on GalaxyPPG at equal median width (20.7~bpm, normalized score). Grey: one threshold on the scale learned from the 30 development participants. Blue: window-level calibration with the scale and threshold learned from the development and the 30 PPG-Sport participants (left wrist). (a) Coverage per protocol phase, pooled over participants. The dashed line is the 90\% target. (b) Median interval width per phase.}
\label{fig:crosssensor}
\end{figure*}

\begin{table}[t]
\centering
\caption{Exploratory cross-sensor calibration on GalaxyPPG (normalized score). Calibration persons: the 30 development participants, alone or with the 30 PPG-Sport participants (left wrist). Same width: a comparator, not a calibration method, with one threshold applied to the original scale and chosen only to match the median interval width of window-level calibration with PPG-Sport, without using the reference HR of GalaxyPPG. Coverage in \%, width in bpm.}
\label{tab:crosssensor}
\setlength{\tabcolsep}{2.4pt}
\footnotesize
\begin{tabular}{llccccc}
\toprule
 & & & Width & \multicolumn{3}{c}{Coverage (\%)} \\
\cmidrule(lr){5-7}
Calibration persons & Calibration & At target & (bpm) & Walk. & Jog. & Run. \\
\midrule
Development & Window-level & 14/23 & 15.0 & 71 & 38 & 38 \\
 & Person-level & 21/23 & 17.7 & 78 & 52 & 46 \\
 & Person-quantile & 23/23 & 20.1 & 82 & 62 & 53 \\
 & Same width & 23/23 & 20.7 & 83 & 64 & 55 \\
\midrule
+ PPG-Sport & Window-level & 23/23 & 20.7 & 88 & 77 & 69 \\
 & Person-level & 23/23 & 32.0 & 92 & 81 & 74 \\
 & Person-quantile & 23/23 & 41.6 & 94 & 87 & 77 \\
 & Motion-stratified & 22/23 & 11.7 & 93 & 84 & 76 \\
\bottomrule
\end{tabular}
\end{table}

With the 60 calibration persons, the scale model assigned more weight to motion. A one-standard-deviation increase in motion level changed the fitted $\log(|e|+1)$ by 0.32 instead of 0.12, and the effect of disagreement rose from 0.48 to 0.58, whereas that of the spectral SNR fell from $-0.20$ to 0.04. On GalaxyPPG, all 23 participants reached the target with window-level, person-level and person-quantile calibration (Table~\ref{tab:crosssensor}). With window-level calibration, coverage rose from 71\%, 38\% and 38\% to 88\%, 77\% and 69\% during walking, jogging and running, with participant-bootstrap gains of 17 (8 to 27), 38 (27 to 49) and 30 (19 to 41) points. Part of this gain stems from wider intervals, since the median width grew from 15.0 to 20.7~bpm. As a comparator with the same median width, a threshold on the original scale was chosen from the interval widths alone, without the reference HR. It also brought 23 participants to target, but it covered 64\% of the jogging and 55\% of the running windows. The scale learned with PPG-Sport gained 13 (7 to 20) and 14 (7 to 22) points there, with an unchanged overall coverage (difference 0.0, $-0.4$ to 0.5). The equality holds for the median width only. The mean width rose slightly, from 33.0 to 34.1~bpm, and a threshold on the original scale matched to this mean width covered 56\% of the running and 66\% of the jogging windows, so the gain persisted (13 and 11 points). The scale learned with PPG-Sport thus mainly added width to walking, jogging and running, taking 1 to 2~bpm from the typing and stress windows (Fig.~\ref{fig:crosssensor}). The right wrist yielded a consistent picture, with 23 of 23 participants at target, a median width of 19.3~bpm and a running coverage of 72\% with window-level calibration. Intense motion nevertheless remained costly. During jogging and running, the median widths reached 139 and 95~bpm with window-level calibration, so the intervals often indicated that the HR was essentially unknown.

A control within the E4 data supports this reading. Calibrating within GalaxyPPG in leave-one-subject-out, on the other 22 participants whose protocol includes jogging and running, raised window-level coverage to 69\% during jogging and 57\% during running, with a median width of 10.4~bpm, but brought only 11 of 23 participants to target. Pooling these 22 participants with the 30 development participants, who dominate the windows, left running coverage at 43\%. What matters is therefore the share of intense motion among the calibration windows, whatever the wristband, rather than the mere presence of such persons.

\section{Discussion}\label{sec:discussion}

\subsection{What person-level calibration brings}
Calibrated intervals provide the user of a wrist PPG device with an indication of when the HR estimate is unreliable. In practice, a device could display the estimate only when the interval is narrower than a chosen width, flag wider intervals as unreliable, or suppress HR-based alarms during them, and a clinician reviewing ambulatory data could discard the flagged segments instead of reading erroneous values as tachycardia or bradycardia. The results show that this indication must be assessed by wearer, because coverage over pooled windows hid 6 of 15 participants below target in each development dataset, and by activity, because coverage over a recording hid the failures during intense motion.

\subsection{Estimator, signal transfer and calibration}
The calibration is a layer placed downstream of the estimator rather than a property of MAST. It requires only the estimate and a scale of its error, and the same calibration rules were applied to MAST, with the scale given by the three descriptors, and to BeliefPPG, with the scale given by its posterior SD. With BeliefPPG, whose MAE on the 43\,001 GalaxyPPG windows matched with MAST was 3.2~bpm against 8.2~bpm for MAST, window-level calibration again left participants below target, person-level calibration brought more of them to target, and running remained the weakest activity. A more accurate estimator narrows the intervals, but it does not remove the need to calibrate by wearer and to verify coverage by activity. Estimation and calibration are therefore complementary, and the calibration can be placed after any estimator that a device already uses. Independence from the estimator does not, however, imply independence from the sensor, since the scale is only as informative as the descriptors computed from the signals of the device.

\subsection{Two objectives at the level of the person}
Person-level and person-quantile calibration address two distinct objectives. Person-level calibration guarantees the coverage of a window of a new wearer on average (O1), and its gain in persons at target comes from the finite-sample correction. This correction is conservative, because the proof bounds the contribution of the unseen wearer by its worst case, which explains mean coverages well above the 90\% target. The contribution of person-level calibration is therefore a guarantee and a diagnosis at the level of the person, not a more efficient trade-off, as Table~\ref{tab:tradeoff} confirms. With 14 calibration participants, the level was 96.4\% and the median interval 12 to 13~bpm wider than with window-level calibration. With 29, the level fell to 93.1\% and the gain shrank to 6 participants. This is consistent with the smaller correction required by a larger calibration cohort, although the two settings also differ in dataset composition. Recording lengths differed by at most a factor of about 2 here, which is why equal-person weighting added little, but the two weightings are not interchangeable in Proposition~\ref{prop:coverage} when lengths differ. Person-quantile calibration targets the probability that a new wearer reaches the target (O2). Its threshold is set by the participants with the largest within-person score quantile, as S11 showed in WESAD, and its advantage over person-level calibration was within the bootstrap uncertainty and disappeared on the development data under split calibration.

\subsection{Activities and composition of the calibration data}
Some activities remain challenging because the estimator itself fails during them. During jogging and running, its estimate can stay far below the true HR for minutes. The descriptors detected these windows, but the learned scale was too small. During running, participant 12 (Fig.~\ref{fig:example}) had a median disagreement of 60~bpm and a median interval half-width $\hat q\,\sigma(x)$ of 88~bpm, which the intersection with 40--200~bpm reduced to a median width of 113~bpm, but a median error of 98~bpm. Because the disagreement is clipped at 60~bpm and the scale is log-linear in bounded descriptors, $\sigma(x)$ saturates for the worst windows while the error keeps growing, and errors of this size were absent from the development data. BeliefPPG, with a much smaller error, showed the same pattern, so the difficulty is not due to MAST alone. The cross-sensor experiment points to a remedy on the calibration side. Calibration persons with intense motion taught the scale model to widen the intervals during motion, and at equal median width this raised running coverage by 14 points. Together with the E4 control, this indicates that the composition of the calibration cohort matters in addition to the calibration rule, and that calibration data should span the activities of the intended use in sufficient proportion.

\subsection{The cost in width}
Improved coverage comes at a cost in width. The three scalar calibrations move along one coverage-width curve, and calibration within motion classes, the only variant that changed the shape of the intervals, raised coverage during motion with intervals covering about 70\% of the HR range, without increasing the number of participants at target. Its classes are defined by motion level and mix activities with very different errors. Classes defined by activity recognition constitute a natural next step, provided that enough persons perform each activity, and they should be evaluated on independent data.

\subsection{Limitations}
Several limitations bound these conclusions. The guarantees established for the split procedure do not directly extend to the cross-fitted implementation, because the calibration scores and the final scale model come from different fits, so its coverage was evaluated empirically. Under split calibration, where the propositions apply, the results were close, with 27.1 of 30 development participants at target for both person-level and person-quantile calibration and 22.4 and 22.95 of 23 GalaxyPPG participants. The cohorts are small, with 30 development and 23 external participants. The development and external cohorts were recorded with the Empatica E4, whereas the exploratory cross-sensor experiment also used PPG-Sport, recorded with the EmbracePlus. On PPG-Sport, the signal processing did not transfer to this wristband. This limits MAST and the descriptors, whose settings are specific to the E4, rather than the calibration, but it means that a new device needs its own check of the estimator and of the descriptors before calibration. The cross-sensor experiment mixes calibration persons from two wristbands, was designed after the GalaxyPPG results and has no guarantee. GalaxyPPG is mostly sedentary, which makes it a comparatively easy test, and exchangeability across datasets is not established. The settings of MAST were chosen on all development participants, although a nested selection showed no optimistic bias in its error, the settings used being 0.1 to 0.7~bpm worse than the nested ones, and its zero-phase filtering is not causal. As an additional experimental check, the zero-phase filtering was replaced by a single forward pass of the same Butterworth filter in both the spectral tracker and the beat detection. The MAE changed from 9.9 to 10.0~bpm on PPG-DaLiA and from 7.3 to 7.6~bpm on WESAD. The coverage of the calibrated intervals, however, was not re-evaluated with this causal variant. The ECG references of WESAD and GalaxyPPG come from the R-peak detection described in Section~\ref{sec:methods}, validated on PPG-DaLiA, and the large errors of WESAD S11 under stress were not checked against a manual annotation of its ECG. More generally, this validation covered mostly calm conditions, and chest ECG can itself suffer from motion artifacts, so part of the low coverage during jogging and running may reflect reference errors rather than estimator failures. The Gaussian baseline for BeliefPPG relies only on its posterior SD and is likely a weak reference.

\section{Conclusion}\label{sec:conclusion}

Wrist PPG HR estimates can deviate substantially from the true value without warning, and intervals calibrated over pooled windows can conceal wearers and activities below their nominal coverage. Calibrating with the person as the exchangeable unit yields finite-sample guarantees at the level of the person under split calibration. In the experiments, it brought more wearers to the 90\% target at the cost of wider intervals, with a smaller gain for a larger calibration cohort. On GalaxyPPG, person-level and person-quantile calibration brought 21 and 23 of 23 participants to target, against 14 with window-level calibration. Coverage over a whole recording did not ensure coverage during each activity, and it remained low during jogging and running. In an exploratory experiment, adding calibration persons with intense motion from another wristband moved interval width toward motion and raised running coverage at equal median width. The calibration is independent of the estimator, and BeliefPPG showed the same pattern as MAST. The uncertainty of wrist PPG HR estimates should therefore be assessed by wearer and by activity. Such intervals can serve directly as a reliability flag for displayed values, alarms and the clinical review of ambulatory recordings. The scale model is a linear function of three descriptors and the calibration reduces to one threshold, or one per motion class, which should make an embedded implementation simple, although a causal version of the estimator remains to be developed and tested.

\section*{CRediT authorship contribution statement}
\textbf{Lina Jarboui:} Conceptualization, Methodology, Software, Formal analysis, Investigation, Data curation, Visualization, Writing -- original draft, Writing -- review \& editing.

\section*{Declaration of competing interest}
The author declares that she has no known competing financial interests or personal relationships that could have appeared to influence the work reported in this paper.

\section*{Funding}
This research did not receive any specific grant from funding agencies in the public, commercial, or not-for-profit sectors.

\section*{Data availability}
PPG-DaLiA (\url{https://doi.org/10.24432/C53890}), WESAD (\url{https://doi.org/10.24432/C57K5T}), GalaxyPPG (as described in its data descriptor, \url{https://doi.org/10.1038/s41597-025-05152-z}) and PPG-Sport (\url{https://github.com/LaserHu/PPG-Sport}) are publicly available. The code that reproduces all results is available at \url{https://github.com/LINAJARB/ppg-person-conformal}.

\section*{Acknowledgements}
I am grateful to two former colleagues at CROMA, whose frequent comparisons of the heart rates shown by their smartwatches during running and hiking inspired the initial idea for this study.

\appendix

\section{Proofs}\label{app:A}

The notation is that of Sections~\ref{sec:calibration} and~\ref{sec:theory}. The scale model is fitted on persons other than the $m$ calibration persons and the new person $m+1$, and held fixed. Conditionally on these fitting data, the $m+1$ persons are exchangeable as persons. For person $i$, $F_i$ is the empirical distribution of its scores, so that $C_i(q) = F_i(q)$, and $\hat q = \inf\{q : \hat F(q) \geq (1-\alpha)(1+1/m)\}$, so that $\hat F(\hat q) \geq (1-\alpha)(1+1/m)$ by right-continuity of $\hat F$.

\textit{Proof of Proposition~\ref{prop:coverage}.} If $\hat q = +\infty$, the claim is trivial. Otherwise, let $G = \frac{1}{m+1}\sum_{i=1}^{m+1} F_i$ and let $q^\star = \inf\{q : G(q) \geq 1-\alpha\}$, a quantile defined by the same rule for every sample. Since $G$ is a symmetric function of the $m+1$ persons, exchangeability gives $\mathbb{E}[F_{m+1}(q^\star)] = \mathbb{E}[G(q^\star)] \geq 1-\alpha$. Moreover, $G(q) \geq \frac{m}{m+1}\hat F(q)$ for every $q$, so $\hat F(\hat q) \geq (1-\alpha)(1+1/m)$ implies $G(\hat q) \geq 1-\alpha$, hence $\hat q \geq q^\star$. Therefore $C_{m+1}(\hat q) = F_{m+1}(\hat q) \geq F_{m+1}(q^\star)$, and taking expectations gives $\mathbb{E}[C_{m+1}(\hat q)] \geq 1-\alpha$. Equivalently, a window $J$ drawn uniformly among the windows of the new person, independently of the data, satisfies $\Pr(s_{m+1,J} \leq \hat q) \geq 1-\alpha$. \hfill$\square$

\textit{Proof of Proposition~\ref{prop:quantile}.} If $\tilde q = +\infty$, the claim is trivial. Otherwise, the number of windows of the new person with a score at most $\tilde q$ is an integer, so $C_{m+1}(\tilde q) \geq 1-\alpha$ if and only if at least $\lceil (1-\alpha) n_{m+1} \rceil$ of its scores are at most $\tilde q$, that is, if and only if $r_{m+1} \leq \tilde q$. The values $r_1, \dots, r_{m+1}$ are computed in the same way from exchangeable persons with a fixed scale model, so they are exchangeable. The argument breaks ties at random only to make the ranks symmetric. With ties, the non-randomized order statistic $r_{(k)}$ used in the implementation is conservative with respect to this randomized procedure. If $r_{m+1}$ is among the $k$ smallest of the $m+1$ values, at most $k-1$ calibration values lie strictly below it, so $r_{m+1} \leq r_{(k)}$. By exchangeability, this event has probability $k/(m+1) \geq 1-\delta$. \hfill$\square$

Both proofs use only the exchangeability of persons, so they hold whatever the dependence between the windows of a person. They require that the calibration scores and the scores of the new person come from the same scale model, fitted on other persons. The split version of Supplementary Section~S6 satisfies this condition. In the cross-fitted implementation, the calibration scores come from fold models and the final scale model depends on the calibration persons, so the propositions do not apply to it exactly, and its coverage is assessed empirically.

Both guarantees apply to the intervals before their intersection with 40--200~bpm. They also apply after it when the reference HR lies in that range almost surely. Otherwise, the clipped intervals can lose coverage, as for the four GalaxyPPG windows with a reference below 40~bpm.

\textit{Motion-stratified calibration.} Proposition~\ref{prop:coverage} applies separately to each motion class $c$ under three conditions. The class edges must not depend on the reference HR and must treat all persons symmetrically. On GalaxyPPG they are fixed from the development data, and in leave-one-subject-out they are terciles of the motion descriptor over all development windows, a symmetric function of the persons that does not use the reference. The same class rule applies to the calibration persons and to the new person, and the threshold of class $c$ uses only the calibration persons with windows in that class, with the correction counted in these persons. The guarantee then concerns a window drawn uniformly among the windows of the new person in class $c$, given that this person has windows in the class. Here every participant had windows in each of the three classes, so each class used all 14, 29 or 30 calibration persons, and every threshold was finite.

\section{MAST and calibration applied directly to PPG-Sport}\label{app:B}

This analysis followed a plan written before any HR, error or coverage was computed on PPG-Sport: left wrist as the main analysis, right wrist as a sensitivity check, MAST, scale model, thresholds and motion classes taken unchanged from the 30 development participants, and no participant excluded. Each 8-min recording was processed separately, with the reference HR provided with the dataset and the accelerometer downsampled from 64 to 32~Hz. The intervals were built exactly as for GalaxyPPG: the scale model was fitted once on the 30 development participants, and the thresholds of window-level, person-level, person-quantile and motion-stratified calibration were computed from their cross-fitted scores, with the level $(1-\alpha)(1+1/30)$ for person-level calibration and $k = 28$ for person-quantile calibration. No parameter was fitted on PPG-Sport, and no calibration was performed within PPG-Sport.

The accelerometer magnitude was 1.00~g in the stationary condition of participant S01, consistent with the unit of g stated by the dataset, so the motion descriptor is on the same scale as for the E4. MAST did not transfer to this wristband, with the mean errors given in Section~\ref{sec:crosssensor}. On the left wrist, the MAE per condition was 2.7~bpm in the stationary condition, 13.2 during badminton, 15.9 during running, 21.1 during table tennis, 34.5 during walking and 65.4 during basketball. During walking, the median estimate stayed between 42 and 58~bpm while the median reference was between 79 and 122~bpm in 23 of 30 participants, whereas the six participants S22 to S27 were tracked correctly. The descriptors no longer ranked the errors within an activity, with a Spearman correlation between $\sigma(x)$ and $|e|$ of 0.08 during walking, against about 0.6 on GalaxyPPG. In addition, 81\% of the left-wrist windows fell in the upper motion class of the development data, against one third by construction.

Table~\ref{tab:sport} gives the coverage of the calibrations. Coverage stayed between 94\% and 97\% in the stationary condition, but the calibrations could not cover errors of this size elsewhere. The order of the calibrations was the same as on the other datasets. The failure therefore lies in the transfer of the signal processing to the EmbracePlus, in both the estimate and the descriptors, and not in the calibration rules, which can only rescale a scale that no longer follows the error. For this reason, PPG-Sport was used only as a source of calibration persons, in the exploratory experiment of Section~\ref{sec:crosssensor}.

\begin{table}[!htbp]
\centering
\caption{Calibrations of the development data applied to PPG-Sport (30 participants, normalized score). Coverage in \%, width in bpm.}
\label{tab:sport}
\setlength{\tabcolsep}{3pt}
\footnotesize
\begin{tabular}{llcccc}
\toprule
Wrist & Calibration & At target & Worst & Mean cov. & Median width \\
\midrule
Left & Window-level & 1 & 4.7 & 64.8 & 28.5 \\
 & Person-level & 1 & 6.5 & 68.9 & 33.5 \\
 & Person-quantile & 2 & 7.9 & 71.9 & 37.9 \\
 & Motion-stratified & 2 & 8.9 & 76.2 & 47.0 \\
\midrule
Right & Window-level & 0 & 4.1 & 51.7 & 33.5 \\
 & Person-level & 0 & 6.2 & 57.0 & 39.2 \\
 & Person-quantile & 0 & 7.9 & 60.7 & 44.2 \\
 & Motion-stratified & 1 & 11.8 & 67.4 & 55.1 \\
\bottomrule
\end{tabular}
\end{table}

\section*{Declaration of generative AI and AI-assisted technologies in the writing process}
The author used Claude (Anthropic), a large language model, to assist with writing analysis code and with editing the text of this manuscript. The author reviewed and verified all code and text, and takes full responsibility for the content.

\clearpage
\onecolumn
\setcounter{section}{0}
\setcounter{subsection}{0}
\setcounter{table}{0}
\setcounter{figure}{0}
\setcounter{equation}{0}
\renewcommand{\thesection}{S\arabic{section}}
\renewcommand{\thetable}{S\arabic{table}}
\renewcommand{\thefigure}{S\arabic{figure}}
\renewcommand{\theequation}{S\arabic{equation}}
\renewcommand{\theHsection}{supp.\arabic{section}}
\renewcommand{\theHtable}{supp.\arabic{table}}
\renewcommand{\theHfigure}{supp.\arabic{figure}}
\renewcommand{\theHequation}{supp.\arabic{equation}}
\begin{center}
    {\Large\bfseries Supplementary Material}
\end{center}
\vspace{0.5cm}

\section{Score functions and sensitivity to the folds}

The \textit{constant} score $|e|$ gives intervals of constant width before clipping. The CQR score \cite{romano2019cqr} is $s = \max\bigl(\hat\ell(x) - e,\, e - \hat u(x)\bigr)$, where $\hat\ell$ and $\hat u$ are linear quantile regressions of $e$ on the descriptors at levels $\alpha/2$ and $1-\alpha/2$, fitted on at most 8000 windows drawn at random. The interval is $[\hat y + \hat\ell(x) - q,\ \hat y + \hat u(x) + q]$. Crossing of the two quantiles was not corrected, because it was rare and never produced an empty interval with the person-level calibrations (Section~S2). Crossed quantiles can still give a narrower interval than intended, even when the interval is not empty.

Table~\ref{tab:methods} compares the three score functions with person-level calibration on the development data. Constant intervals were the widest (median 62 to 97~bpm) and left the worst participant between 79\% and 85\%. The normalized and CQR scores both reduced the width by about half. Following the criteria fixed in advance, the normalized score was better on PPG-DaLiA (15 of 15 against 14 of 15 participants at target) and on the pooled data (25 of 30 against 24 of 30). CQR was better on WESAD, where both reached 14 of 15 and CQR had a higher worst participant. The two adaptive scores therefore perform similarly. The normalized score is kept as the main one for its single interpretable scale.

\begin{table}[!htbp]
\centering
\caption{Score functions with person-level calibration (development data, leave-one-subject-out). At target: number of participants with coverage of at least 90\%. Mean cov.: unweighted mean of per-participant coverages. Width: median and mean over all test windows.}
\label{tab:methods}
\footnotesize
\setlength{\tabcolsep}{2.5pt}
\begin{tabular}{llccccc}
\toprule
Calibration & Score & At target & Worst & Mean cov. & \multicolumn{2}{c}{Width (bpm)} \\
 & & & & & median & mean \\
\midrule
PPG-DaLiA & constant & 13/15 & 81.0\% & 96.3\% & 97 & 95 \\
 & normalized & 15/15 & 90.7\% & 96.5\% & 37 & 48 \\
 & CQR & 14/15 & 88.1\% & 96.5\% & 37 & 45 \\
WESAD & constant & 14/15 & 84.9\% & 96.4\% & 68 & 67 \\
 & normalized & 14/15 & 86.1\% & 96.4\% & 34 & 42 \\
 & CQR & 14/15 & 87.6\% & 96.3\% & 32 & 37 \\
Both & constant & 24/30 & 79.2\% & 93.1\% & 62 & 59 \\
 & normalized & 25/30 & 83.5\% & 93.2\% & 28 & 37 \\
 & CQR & 24/30 & 86.2\% & 93.1\% & 27 & 34 \\
\bottomrule
\end{tabular}
\end{table}

The assignment of persons to the five folds was redrawn five times at random within PPG-DaLiA and within WESAD (normalized score). These draws probe this choice without covering all possible assignments. With person-level calibration, 15 of 15 PPG-DaLiA participants and 14 of 15 WESAD participants reached the target for every draw, and the median width ranged from 36.5 to 37.0~bpm and from 33.5 to 33.8~bpm. With person-quantile calibration, WESAD kept 14 of 15 participants at target for every draw, with median widths from 38.9 to 40.0~bpm. PPG-DaLiA reached 15 of 15 for three draws and 14 of 15 for two, with a worst participant at 88.8\% and median widths from 34.5 to 36.5~bpm. With 14 calibration persons, the threshold of person-quantile calibration is the largest $r_i$, which explains this sensitivity.

\section{Quantile crossing in CQR}

Crossing of the two quantile regressions was not corrected. Replaying exactly the random subsampling of each experiment, with the same seeds and one fit per calibration set, the two quantiles crossed for 20 test windows when calibrating within WESAD, for 2 with both datasets, and never within PPG-DaLiA or on GalaxyPPG. No interval was empty with person-level calibration. With window-level calibration, 19 and 1 of these windows gave an empty interval, counted as not covered.

\section{Alignment of BeliefPPG}

BeliefPPG processes seven consecutive 8~s windows with a 2~s shift and returns one output per position. Output $j$ was matched to window $j + d$ of the window grid and tested the offsets $d = 0, \dots, 8$ on PPG-DaLiA and WESAD only. The offset $d = 5$ minimized the MAE (2.5~bpm, against 2.8 and 2.9~bpm for $d = 4$ and $d = 6$) and was applied unchanged to GalaxyPPG, without re-optimization. The decoding is causal over successive outputs, since sum-product decoding is a forward recursion, but the output matched to a window uses 2~s of signal after its end, which amounts to a latency of 2~s. BeliefPPG returns no output for the first five windows and the last window of each recording. Eleven of these 138 windows already lacked a valid ECG reference, so 127 windows were lost and 43\,001 matched windows remained. With 22 calibration participants, person-level calibration used the level $(1-\alpha)(1+1/22) = 94.1\%$ and person-quantile calibration used $k = \lceil 0.9 \times 23 \rceil = 21$.

\section{Example recordings}

In the stress windows of WESAD participant S11, the median spectral SNR was $-5.3$~dB against $0.6$~dB at rest in WESAD, the median disagreement was 38~bpm against 3~bpm, and the median width rose to 59~bpm. The median error, however, reached 71~bpm, beyond the scale that the model learned from the other participants for such descriptor values.

\section{Comparison with the methods of Dunn et al. and sensitivity checks}

Table~\ref{tab:ablation} crosses the two weightings with the two corrections. Person weights are $1/n_i$, so they differ from window weights whenever recording lengths differ, here by a factor of up to 2.0 in PPG-DaLiA, 1.35 in WESAD and 2.04 among the 30 development participants, which calibrate both the pooled setting and GalaxyPPG. On the pooled out-of-sample scores of each development setting, the thresholds of the two weightings differed by at most 1.1\% in relative terms at the same correction. This explains the identical counts and widths, while the mean coverages still differ slightly.

\begin{table}[!htbp]
\centering
\caption{Ablation of person-level calibration (normalized score). Weights are equal per window or per person. The correction uses the level $(1-\alpha)(1+1/N)$ with $N$ the number of calibration windows ($N = n$) or persons ($N = m$). The first column is window-level calibration and the last one is person-level calibration.}
\label{tab:ablation}
\footnotesize
\setlength{\tabcolsep}{3pt}
\begin{tabular}{llcccc}
\toprule
 & Weights & window & person & window & person \\
 & Correction & $n$ & $n$ & $m$ & $m$ \\
\midrule
PPG-DaLiA & At target & 9/15 & 9/15 & 15/15 & 15/15 \\
 & Mean cov. (\%) & 90.1 & 90.2 & 96.5 & 96.5 \\
 & Width (bpm) & 25 & 25 & 37 & 37 \\
\midrule
WESAD & At target & 9/15 & 9/15 & 14/15 & 14/15 \\
 & Mean cov. (\%) & 89.9 & 90.0 & 96.3 & 96.4 \\
 & Width (bpm) & 21 & 21 & 33 & 34 \\
\midrule
Both & At target & 19/30 & 19/30 & 25/30 & 25/30 \\
 & Mean cov. (\%) & 90.0 & 90.0 & 93.1 & 93.2 \\
 & Width (bpm) & 24 & 24 & 28 & 28 \\
\midrule
GalaxyPPG & At target & 14/23 & 14/23 & 21/23 & 21/23 \\
 & Mean cov. (\%) & 91.9 & 91.9 & 93.9 & 94.0 \\
 & Width (bpm) & 15 & 15 & 18 & 18 \\
\bottomrule
\end{tabular}
\\[2pt]
\parbox{\columnwidth}{\footnotesize At target: number of participants with coverage of at least 90\%. Mean cov.: unweighted mean of per-participant coverages. Width: median over all test windows. GalaxyPPG: calibration on PPG-DaLiA and WESAD.}
\end{table}

Table~\ref{tab:dunn} compares, within the protocol of this paper and with the same scale models, the calibrations with the three methods of Dunn et al. \cite{dunn2023twolayer} (normalized score, same scale models). CDF pooling uses the equal-weight mixture of the person distributions at level $1-\alpha$, without correction. The factor $1+1/m$ of Proposition~1 accounts for the new person being one of $m+1$ exchangeable persons, and without it the proof does not hold. Lee et al. showed that CDF pooling is person-level calibration at the level $\alpha' = \alpha + (1-\alpha)/(m+1)$, which guarantees only $(1-\alpha)\,m/(m+1)$, that is, 87.0\% for $m = 29$ \cite{lee2026hierarchical}. Single subsampling keeps one random window per calibration person and applies split conformal prediction to these $m$ scores. Its results are averaged over 50 draws, with the range of the number of persons at target in parentheses. Repeated subsampling averages over 100 such subsamples the split conformal p-values $(1 + \#\{i : s_i \geq s\})/(m+1)$ and keeps the values whose average is at least $\alpha$, following Dunn et al. Motion-stratified calibration applies person-level calibration within the three motion classes.

\begin{table}[!htbp]
\centering
\caption{Calibration rules (normalized score). At target: number of participants with coverage of at least 90\%. Width: median over all test windows.}
\label{tab:dunn}
\footnotesize
\setlength{\tabcolsep}{2.5pt}
\begin{tabular}{lcccc}
\toprule
 & \multicolumn{2}{c}{Development (both)} & \multicolumn{2}{c}{GalaxyPPG} \\
Rule & At target & Width & At target & Width \\
\midrule
Window-level & 19/30 & 23.8 & 14/23 & 15.0 \\
Person-level & 25/30 & 28.3 & 21/23 & 17.7 \\
Person-quantile & 27/30 & 32.2 & 23/23 & 20.1 \\
Motion-stratified & 24/30 & 29.6 & 21/23 & 12.6 \\
CDF pooling & 19/30 & 23.9 & 14/23 & 15.0 \\
Single subsampling & 17.3 (11--22) & 25.1 & 16.1 (6--23) & 16.7 \\
Repeated subsampling & 25/30 & 28.2 & 21/23 & 17.6 \\
\bottomrule
\end{tabular}
\end{table}

On GalaxyPPG, excluding the 7 participants whose chest clock was shifted left 10, 14 and 16 of 16 participants at target with window-level, person-level and person-quantile calibration, that is, 62\%, 88\% and 100\%, against 61\%, 91\% and 100\% with all participants. Excluding the 4 windows with a reference below 40~bpm changed no count.

\section{Split calibration}
For each held-out participant, 10 of the remaining persons were drawn at random to fit the scale model, the others computed the threshold, and coverage was evaluated on the held-out participant only, so the three sets of persons were disjoint. For GalaxyPPG, 10 development persons fitted the scale model, the other 20 computed the threshold, and coverage was evaluated on the 23 GalaxyPPG participants. This was repeated 20 times, with the levels 94.7\% and $k = 18$ for 19 calibration persons, and 94.5\% and $k = 19$ for 20. Within a single dataset, the split version is not feasible at $\alpha = 0.1$, since 10 fitting persons leave 4 calibration persons and both calibrations need at least 9.

In split calibration, person-level calibration brought 27.1 of 30 development participants to target on average over the 20 partitions (between 26 and 28), and 22.4 of 23 GalaxyPPG participants (between 22 and 23). Person-quantile calibration brought 27.1 of 30 (between 25 and 28) and all 23 GalaxyPPG participants in 19 of the 20 partitions. Across these experiments, median widths were 0.9 to 3.5~bpm larger with split calibration than with cross-fitting. The split procedure used fewer calibration participants and fitted the scale model on a separate subset. The split procedure satisfies the separation between fitting and calibration required by the propositions, but separation alone does not give the guarantee. The guarantee also requires exchangeability between persons, which the split procedure does not establish between GalaxyPPG and the development persons. Under split calibration, person-level and person-quantile calibration brought the same mean number of development participants to target.

\section{Uncertainty of the coverage per activity}
Table~\ref{tab:actboot} gives participant bootstrap intervals (2000 resamples) for the coverage of selected activities, pooled over windows, with person-level and motion-stratified calibration. These intervals quantify participant-sampling variability conditional on the calibrated thresholds. They do not account for uncertainty in threshold estimation. The difference is computed on the same resamples. On GalaxyPPG, motion stratification raised coverage during walking, jogging and running, and lowered it by 1 to 2 points in the calm phases. On the development data, calibrated on PPG-DaLiA and WESAD together, unlike the per-dataset calibration of Fig.~3 of the article, it raised coverage during stairs, walking, table soccer and cycling, and lowered it during meditation, amusement and stress. For the number of participants at target, its difference with person-level calibration was $-1$ ($-5$ to 3) on the development data and 0 ($-3$ to 3) on GalaxyPPG.

\begin{table}[!htbp]
\centering
\caption{Coverage for selected activities (\%) with person-level (PL) and motion-stratified (MS) calibration, with 95\% participant bootstrap intervals. Development: leave-one-subject-out on PPG-DaLiA and WESAD together. GalaxyPPG: calibration on the development data. Differences are computed from unrounded coverages.}
\label{tab:actboot}
\footnotesize
\setlength{\tabcolsep}{5pt}
\begin{tabular}{lccc}
\toprule
Activity & PL & MS & MS $-$ PL \\
\midrule
\multicolumn{4}{l}{\emph{GalaxyPPG (23 participants)}} \\
rest & 98 (98--99) & 97 (96--98) & $-$1 ($-$2 to $-$1) \\
stress & 98 (95--100) & 96 (92--98) & $-$2 ($-$3 to $-$1) \\
typing & 98 (97--99) & 98 (96--99) & 0 ($-$1 to 0) \\
walking & 78 (66--88) & 86 (77--94) & +9 (+4 to +14) \\
jogging & 52 (39--65) & 72 (59--83) & +20 (+12 to +27) \\
running & 46 (32--60) & 64 (51--76) & +19 (+12 to +26) \\
\addlinespace
\multicolumn{4}{l}{\emph{Development data (30 participants)}} \\
sitting & 99 (99--100) & 98 (97--99) & $-$1 ($-$2 to $-$1) \\
meditation & 96 (94--98) & 90 (86--95) & $-$6 ($-$9 to $-$4) \\
amusement & 97 (96--99) & 94 (91--96) & $-$4 ($-$5 to $-$2) \\
stress & 74 (62--83) & 71 (60--79) & $-$4 ($-$7 to 0) \\
walking & 85 (72--94) & 92 (85--98) & +8 (+3 to +14) \\
cycling & 87 (75--95) & 93 (85--98) & +7 (+3 to +11) \\
table soccer & 76 (65--86) & 85 (77--91) & +8 (+4 to +14) \\
stairs & 79 (68--89) & 93 (88--97) & +14 (+8 to +20) \\
\bottomrule
\end{tabular}
\end{table}

\clearpage
\twocolumn
\bibliographystyle{elsarticle-num}
\bibliography{refs}

\end{document}